\documentclass[final,3p,times,twocolumn]{elsarticle}

\usepackage{amssymb}
\usepackage{amsmath}
\usepackage{cuted} 

\begin{document}
\begin{frontmatter}

\title{Path integral Monte Carlo  simulation of the strongly coupled Cooper pairs dynamic conductivity 
in the Uniform Electron Gas model
} 

\author{Vladimir Filinov$^1$,  Pavel Levashov$^{1}$} 
\address{$^1$Joint Institute for High Temperatures of the Russian Academy of Sciences, \\
	Izhorskaya 13, Bldg 2, Moscow 127412, Russia}


\begin{abstract}  A new path integral Monte Carlo approach to \textit{real--time} quantum dynamics at finite temperatures has been developed 
and used to calculate the density of states, as well the  expressed through density response function the real and imaginary parts of 
dynamic conductivity of the Uniform Electron Gas (UEG) Cooper pairs model describing the exchange-correlation effects and introducing a local phase order parameter.   
The obtained results demonstrate compliance with ones obtained by quantum Monte Carlo for  an effective “bosonic”  model  Hamiltonian 
of the disordered quantum XY model, where the relevant degrees of freedom 
are the phases being the local superconducting order parameter (Physical Review X 4 (2) (2014) 021007). 
The developed approach is based on the linear-response theory, the fluctuation-dissipation theorem linking  
the dynamic structure factor and response function, the Kramers--Kronig relations, 
Wigner formulation of quantum mechanics, the Wiener--Khinchin theorem applied 
to spectral densities of the paths in phase space path integrals and Monte Carlo path integral technique. 
\end{abstract}

\begin{keyword}
UEG Cooper pairs  model, Wigner formulation of quantum mechanics, real--time path integral quantum dynamics, 
response function, density of states, dynamic conductivity, path integral Monte Carlo
\PACS 02.50.Ng \sep 02.70.Ss \sep 05.30.-d \sep  05.60.Gg   
\end{keyword}

\end{frontmatter}

\section{Introduction}\label{sec1}

The aim of this article is to develop a Heisenberg-Wigner  path integral uniform  electron gas (UEG) model of strongly coupled Cooper pairs,
which may be related to high-temperature superconductivity \cite{ginzburg1987high,ginzburg1969superfluidity} 
and to simulate their kinetic  properties by the  \textit{real--time} quantum dynamics Monte Carlo method.  

In literature kinetic coefficients of quantum strongly coupled many--body systems are commonly calculated using \textit{imaginary--time}  
path integral Monte Carlo (PIMC) approach  \cite{Jarrell:PR:1996,hamann2020dynamic}. In this approach the inverse Laplace transform is 
necessary to get the dynamic structure factor (DSF) and related kinetic   quantities via the principle of maximum entropy or 
stochastic sampling procedure. However such a reconstruction of the DSF is not necessarily unique,  
the space of trial solutions expands with the increase of the statistical noise,  
suffers from a strong statistical noise and, as consequence, is very computationally intensive. Moreover, this numerical method 
is limited to the density--temperature region, where PIMC cannot be efficient due to the famous ``fermionic sign problem''. 
 
Here in the framework of modified UEG model, being a two-component Coulomb system of quantum 
electrons and uncorrelated positive charges simulating a neutralizing background, we define 
Cooper pair obtaining the basic features of the well known Bardeen-Cooper-Schrieffer (BCS) 
theory \cite{bardeen1957theory,cooper1956bound} 
(pairs of bound electrons with equal and opposite momentum and spin forming  localized "quasi-bosons"), 
which attract each other and have the tendency 
to "condense" into coherent many-body Cooper pairs state, which may be the superconducting--like  quantum state. 
For simplicity,  the developed model does not consider the physical mechanisms  of Cooper pairing,  
such as specific electron-phonon interaction, spin fluctuations, magnetic exchange, ionic interactions caused by oxygen and so on 
\cite{ginzburg1987high,ginzburg1969superfluidity,maksimov2000high,maksimov2007ab,he2011single}. 

Monte Carlo simulation of the ensemble of strongly coupled Cooper pairs demonstrates  
arising a quasi-gap (or gap)  in the continuous energy spectrum of UEG near the Fermi energy. 
Such gap appears due to many-body Cooper pairs effects and may lead to superconductivity--like state, 
since small excitation such as scattering of electrons are forbidden \cite{swanson2014dynamical}.

In  \cite{alexandru2016monte} the \textit{real--time} dynamics approach involving  Monte Carlo studies is restricted by the sign problem 
that emerges from a highly oscillatory phase of the Feynman path integral. The key idea of \cite{alexandru2016monte} is to deform 
the path integration domain to a complex manifold where the phase oscillations are mild and the sign problem is manageable. 

Analogously in Monte Carlo studies \cite{filinov2020lefschetz} the basic idea is to choose the Lefschetz thimbles 
as manifolds approaching the saddle point of the integrand. On thimble the imaginary part of the complex-valued action remains constant. 
As a result the integrand on each thimble does not oscillate, so the “sign problem” disappears and the integral can be 
calculated much more effectively. The developed approach allows also the Monte Carlo finding saddle points in 
the complexified domain of path integral integration. However this approaches requires analytical continuation of 
real  effective interparticle potential or pseudopotential on the complex manifold, what is often  non unique due to 
the practically empiric nature of interparticle interaction. 

To avoid complex-valued interparticle potentials of analytical continuation 
a generalization of the filtering procedure \cite{filinov1986calculation} was proposed for the practical solution of the  Feynman integrals “sign” problem , 
in which explicit oscillatory partially cancels the oscillatory part of the original integrand \cite{wang2001generalized}.  

To overcame these shortcomings, we present a new path integral \textit{real--time} quantum dynamics approach 
for calculating the response function and  kinetic coefficients for a strongly coupled degenerate system of 
quantum particles (in particular, real and imaginary parts of the dynamic conductivity). 
This article is based on the ideas of our recent papers \cite{filinov2025density,filinov2026real} and 
so to avoid repetitions of some mathematical expressions and formulas we present here a brief description of the main concepts and 
their developments, while other details are described in Supplemental material (SM). Our numerical WIPMC approach (Wigner Path Integral Monte Carlo)
requires  a lot of preliminary analytical consideration based on the linear-response theory, 
Kramers--Kronig relations, Wigner formulation of quantum mechanics, path integral technique and Wiener--Khinchin theorem 
applied to spectral densities of the paths in path integrals. 
As a result, the DSF can be expressed through the generalized Wigner function represented as a path integral. 
The developed method offers a wider possibility in 
treatment kinetic coefficients properties as it is formulated in the phase space and explicitly uses the momenta and coordinates of particles. 

The developed approach differs significantly from the most traditional techniques excellently reviewed in 
\cite{Tatr,gaspard1995new,langouche2013functional,jain2004semiclassical}, where the general background of the Weyl--Wigner representation of quantum mechanics, 
semiclassical methods, path integral representation of propagators, $\hbar$-expansion and the relation between quantum and classical mechanics have been 
discussed. However, these techniques often  presuppose the existence of small physical parameters responsible for quantum statistics and wave interference 
effects and can hardly describe subtle peculiarities of the most interesting strongly coupled quantum systems. Numerical approaches based on the density 
functional theory \cite{Plagemann:PRL:2012} suffer from an inaccurate energy spectrum of the system and to a large extent depend 
on exchange--correlation functionals.  

This paper presents in: 
sec. 2  Real--time quantum dynamics and UEG Cooper model; 
sec. 3  Linear-response theory  and dynamic susceptibility; 
sec. 4  Density structure factor; 
sec. 5  Brief Wigner formulation of quantum mechanics; 
sec. 6  Heisenberg--Wigner path integral representation; 
sec. 7  Effevtive interaction of Cooper pairs; 
sec. 8  Basic ideas of the Heisenberg-Wigner  path integral Monte Carlo  simulations
sec. 9  Results of our simulations of the density of states and real and imaginary parts of the dynamic conductivity; 
sec. 10 the Discussion. 

\section{Real--time quantum dynamics and UEG Cooper model}
The present study of kinetic coefficients  of ensemble of Cooper pairs is based on the simulations 
of  quantum  \textit{real--time} dynamics of electrons 
in a modified UEG model being a two-component Coulomb system of quantum electrons and uncorrelated positive charges simulating 
a neutralizing background. 

Here electron coordinates are described the $3D$ vector of operator $\hat{Q}^{(j)}$ ($j=1,\dots 2N$), while 
coordinates of  electron pair (EP) are denoted by 
$\hat{Q}_l  \equiv \{ \hat{\boldsymbol Q}_l$, $\underline{\hat Q_l} \}$ ($l=1,\dots N$). 
The density operator 
$\hat{\rho}(\hat q) = \frac{1}{\sqrt{N}}\sum_l^N [ \delta( \hat q - \hat{\boldsymbol Q}_l) + \delta( \hat{q} -\hat {\underline{Q_l}})]$] 
has  Fourier transforms 
$\hat\rho(k, \hat Q ) \equiv \frac{1}{\sqrt{N}}\sum_l [e^{-i\langle k| \hat{\boldsymbol Q}_l \rangle}+e^{-i\langle k|\underline{ \hat Q}_l \rangle}] $  
for any $3D$ vector $k$. 

We are going to model ensemble of $N$ Cooper pairs by introducing bound state, opposite  spins and momenta for each EP.  
We will consider  time evolution of the density structure factor (DSF) of 
Cooper pairs and related kinetic coefficients. 
Similar approach  has been already used for Monte Carlo calculation conductivity by Kubo formula \cite{filinov2026real} 
in standard UEG model. 

\section{The linear-response theory  and Dynamic susceptibility.}
The Hamiltonian of the $2N$ electron of UEG model ${\hat H}={\hat K}+{\hat U}^c$ contains the kinetic energy ${\hat K}$ and 
Coulomb interaction energy $\hat U^c$. 
We assume the presence of a perturbing abiabatically switched electric field 
$E(t)=E\cos \omega t  \exp \varepsilon t$ (where $\varepsilon \rightarrow +0$) uniform in space and changing periodically in time with a frequency $\omega$  
\cite{zubarev1996statistical}. 
In the presence of matter the electric displacement vector $D$ can be introduced as $D = \epsilon E$, where $\epsilon$ 
is the permittivity tensor. Then the Hamiltonian takes the following form 
${\hat H}_A = {\hat H} - \hat{A} \cos \omega t \exp \varepsilon t, $    
where $\hat{A}=eD \cdot \left( \sum_{j=1}^{N} (\hat{\boldsymbol Q}_l +\underline{\hat Q_l} ) \right)= D \cdot \hat{\Pi}(\hat Q)$,  
$e$ is the elementary charge, 
$\hat{\Pi}(\hat Q)$ is the dynamic system 
variable (operator) of the electric polarization   coupled to the electric field, $D \cdot \hat{\Pi}(\hat Q) \equiv  \langle D| \hat{\Pi}(\hat Q)\rangle $ 
is the scalar product of the $3D$ vector $D$ and vector operator $\hat{\Pi}(\hat Q)$. 

When the electric field disturbs  the equilibrium state of the system then 
the response of the system is measured as 
a dynamic vector  operator 
$ \hat{J}= \frac{{\rm d}}{{\rm d} t} \hat{\Pi}(\hat Q)$ 
that is the arising  electric current density operator if the volume of the system is unity. 
We will use the units with $e=1$,  $\hbar=1$ and the Boltzmann constant $k_B = 1$. and $ \beta \omega \rightarrow \omega  $ for simplicity.

In the linear-response theory \cite{zubarev1996statistical} 
the $\nu$-component of the electric current density vector can be presented by the Kubo formula 
\begin{multline}
	\langle \hat J_{\nu}(t) \rangle \equiv \mbox{Tr}\big(e^{-\beta\hat{H}} \hat{J}_{\nu} \big) = {}\\ 
	- \sum_{\mu}   \int_{-\infty}^{\infty}  \,  {\rm d} t^\prime  
	\tilde{\chi}_{\nu,\mu}(t-t^\prime) D_{\mu} \equiv  {}\\ 
	\sum_{\mu}\mbox{Re}\{ {\varsigma_{\nu,\mu}(\omega)} e^{-{\rm i}\omega t + \varepsilon t}\} D_{\mu}, 
	\label{INI}
\end{multline}
where 
$
\tilde{\chi}_{\nu,\mu}(t-t^\prime) = - {\rm i} 
\theta(t-t^\prime ) \mbox{Tr} {\hat{\rho}_0 [\hat{J}_{\nu}(t), \hat{\Pi}_{\mu}(\hat Q,t^\prime)]}= 
-{\rm i}\theta(t-t^\prime ) \langle [\hat{J}_{\nu}(t),\hat{\Pi}_{\mu}(\hat Q,t^\prime)]\rangle_0, \, 
$
$\langle [\hat{J}_{\nu}(t),\hat{\Pi}_{\mu}(\hat Q,t^\prime)]\rangle_0
=\langle \frac{{\rm d}}{{\rm d}t}\hat{\Pi}_{\nu}(\hat Q,t) \hat{\Pi}_{\mu}(\hat Q,t^{\prime})\rangle_0-
\langle  \hat{\Pi}_{\mu}(\hat Q,t^{\prime})\frac{{\rm d}}{{\rm d}t}\hat{\Pi}_{\nu}(\hat{Q},t) \rangle_0$; 
the time dependence of operators, i.\,e., $\hat{J}(t)$, $\hat{\Pi}(\hat Q,t)$ means the Heisenberg representation for $\hat{H}$:  
$\hat{\Pi}(\hat Q,t) = e^{\text{i} \hat H t} \hat\Pi(\hat Q) e^{-\text{i} \hat H t}$;
the $\theta$-function  guarantees causality, $\hat\rho_0$ is the normalized by partition function 
equilibrium density matrix and $\rm i$ is the imaginary unit. 

Then let us present  susceptibility $\varsigma_{\nu,\mu}(\omega)$ and the linear response function $\chi(k,k^{\prime},\omega) $ 
\textbf{through the density--density response function}  as 
$
\varsigma_{\nu,\mu}(\omega) =
{\rm i} \omega\,   \frac{\partial^2 }{\partial {k_{\nu}}\partial {k^\prime_{\mu}}}  
\chi(k,k^{\prime} ,\omega ) \big |_{k^\prime=k=0}$ \cite{zubarev1996statistical,sturm1993dynamic}, 
where   
$\chi(k,k^{\prime},\omega) = \lim_{t\to t'}\bigl(-{\rm i} \int_{-\infty}^{\infty}{\rm d} t e^{{-\rm i}\omega t + \varepsilon t } \\ 
\times \theta(t-t^\prime ) 
\langle [ \hat{\rho^*}(k, \hat{Q}, t) \hat\rho(k^\prime, \hat{Q}^\prime, t^\prime) ]\rangle_0\bigr)$, $\varepsilon\to +0$.  

Then according to  the \textbf{fluctuation-dissipation theorem}
we present the imaginary part of the response function $\chi(k,k^{\prime} ,\omega) $ 
through the density structure factor (DSF) $S_{\rho\rho}(k,k^\prime, \omega)$, 
\begin{equation}
	\mbox{Im}\chi(k,k^{\prime} ,\omega)\big |_{k^\prime=k} = 2\pi \tilde{\rho} S_{\rho\rho}(k,k^\prime, \omega) 
	\label{chii}
\end{equation} 
where $\tilde{\rho}$ is the electron density \cite{zubarev1996statistical,sturm1993dynamic}.  

\section{Density structure factor}\label{hf}  
The DSF $S_{\rho\rho}(k,k^\prime, \omega)$ is the space and time Fourier transform of the density-density correlation function. 
For convenience we will use DSF  in a symmetric form $S(k, k^\prime, \omega)$ \cite{doll1990equilibrium} 

\begin{multline}
	S_{\rho\rho}(k,k^\prime, \omega)=  
	Z^{-1}\int_{-\infty}^{\infty} {\rm d}  t  \, e^{-{\rm i} \omega t } \\
	\mbox{Tr}\left(e^{-\beta{\hat{H}}} e^{{\rm i} \hat{H} t } \hat\rho^*(k, \hat Q) 
	e^{{-\rm i}\hat{H} t }  \hat\rho(k^\prime, \hat Q)  \right)
	\\
	= \exp\left( \frac{\omega}{2} \right)  Z^{-1} 
	\int_{-\infty}^{\infty}  {\rm d}  t \,  e^{-{\rm i} \omega  t } \\
	\mbox{Tr}\left(e^{ {\rm i}\hat{H}t_{\rm c}} \hat\rho^*(k, \hat Q)  e^{{-\rm i}\hat{H}t_{\rm c}^{*}}
	\hat\rho(k^\prime, \hat Q)  \right)\, \\
	\equiv  \exp\left( \frac{\omega}{2}\right) 
	S(k, k^\prime, \omega), 
	\label{CFAA1}
\end{multline}
where $\beta =1/T$ is the reciprocal temperature, $t_{\rm c}=  t + {\rm i} \beta $ is  a complex-valued ``time''. 
The term  $e^{ {\rm i}\hat{H}t_{\rm c}} e^{i \langle k|  \hat Q_l \rangle} e^{{-\rm i}\hat{H}t_{\rm c}^{*}} $ 
in Heisenberg representation corresponds to ``time'' $t_{\rm c}$, 
$Z\left( 2N,V,T \right) 
=\mbox{Tr}\big(e^{-\beta\hat{H}}\big)$ is the canonical partition function, 
of the system (it will be eliminated in Monte Carlo simulation). 
Further we will consider only the case $k = k'$: $S(k, \omega)\equiv S(k, k^\prime, \omega)|_{k=k^\prime}$. 

\section{Wigner formulation of quantum mechanics }\label{sec6}

The Wigner representation of DSF ($S(k,\omega)$)  of ensemble of EPs can  be represented 
through the Weyl symbols of the density operator $\hat{\rho}$ in form 
\begin{multline}
	S(k,\omega) = Z^{-1}  \hspace{-4pt}\int {\rm d} t \,e^{-{\rm i} \omega t}\, 
     \hspace{-4pt}\int{\rm d}\overline{q} \, {\rm d} 
	\overline{\overline{q}} \, {\rm d}\widetilde{q} \,{\rm d} \tilde{\tilde{q}} \, \\
	\times {} \left\langle \overline{q}\left |\hat\rho^*(k, \hat Q)  \right| \overline{\overline{q}} \right\rangle  
	\left\langle  \overline{\overline{q}}  \left|e^{{\rm i}\hat{H}t_{\rm c}}\right|
	\widetilde{q} \right\rangle  {}
    \left\langle \widetilde{q} \left | \hat\rho(k, \hat Q)  
	\right| \tilde{\tilde{q}} \right\rangle 
	\left\langle  \tilde{\tilde{q}} \left|e^{-{\rm i} \hat{H}t^*_{\rm c}}\right| \overline{q}  \right\rangle\\
	=(2\pi)^{-12N}  {}  
	\hspace{-4pt} \int\hspace{-3pt} {\rm d}\overline{PQ} \, {\rm d} \widetilde{PQ} 
	\,\rho^*(k,\overline{ Q}) 	\rho(k,\widetilde{ Q})   \, 
    F\left(\overline{PQ};\widetilde{PQ} ;\omega \right) 
	\label{CCFA2}
\end{multline}
where  $\overline{P}$,  $\overline{Q}$ and $\widetilde{P}$,  $\widetilde{Q}$  are a short-hand notations  of 
phase space  variables for momenta and coordinates of $2N$ electrons  
, $\overline{Q}=(\overline{q}+\overline{\overline{q}})/2$,  
$\widetilde{Q} =(\tilde{q}+\tilde{\tilde{q}} )/2$, 
$\overline\xi = \overline{\overline{q}} - \overline{q}$, 
$\widetilde\xi = \tilde{\tilde{q}} - \tilde{q}$ 
and
\begin{multline}
	F\left(\overline{PQ};\widetilde{PQ} ; \omega \right)  
	=Z^{-1}	 \int {\rm d} t e^{-\rm i \omega t } \\ 
	\times \int\int {\rm d}\overline{\xi}\, {\rm d}\widetilde{\xi}\, 
	e^{{\rm i} \langle \overline{P}| \overline{\xi}\rangle}e^{{\rm i}\langle\widetilde{P}|\widetilde{\xi}\rangle} 
	G\left(\overline{Q\xi};\widetilde{Q\xi} ; t \right) , \\
	G\left(\overline{Q\xi};\widetilde{Q\xi};t\right)\equiv 
	G^+\left(\overline{Q\xi};\widetilde{Q\xi} ; t \right) G^-\left(\widetilde{Q\xi};\overline{Q\xi} ;t\right) \\
	\equiv	\left\langle \overline{Q}+\frac{\overline{\xi}}{2} 
	\left|e^{{\rm i}\hat{H}t_{\rm c}}\right|
	\widetilde{Q}-\frac{\widetilde{\xi}}{2}  \right\rangle 	
	\left\langle \widetilde{Q}+\frac{\widetilde{\xi}}{2} \left|e^{-{\rm i} \hat{H}t^*_{\rm c}}\right|
	\overline{Q}-\frac{\overline{\xi}}{2}  \right\rangle 
	\label{CCFA3}
\end{multline}

Let us stress  that we consider $\{ \overline{\boldsymbol Q}_l$, 
$\underline{\overline{Q}_l} \}$ as vectors of coordinates of  two  electrons 
in  pair number $l$ 
and we  imply a short-hand notations $\overline{PQ}$  
for $(6+6)N$-dimensional phase space coordinates for electron pairs, 
$\overline{Q}  \equiv \{ \overline{\boldsymbol Q}$, $\overline{\underline{ Q}} \}$, 
$\overline{P}  \equiv \{ \overline{\boldsymbol  P}$, $\overline{ \underline{ P}} \}$ , 
which are  vectors of coordinates and momenta 
at ``inital time'' $t=0$. 
Analogously  for ``current time''  we use notation 
$\widetilde{Q}  \equiv \{ \widetilde{\boldsymbol Q}$, $\underline{ \widetilde{Q}} \}$ and 
$\widetilde{P}  \equiv \{ \widetilde{ \boldsymbol P}$, $\underline{ \widetilde{ P}} \}$. 

The function $F\left(\overline{PQ};\widetilde{PQ} ;\omega  \right)$ is presented by the Fourier transforms of the 
product of the ``symmetric in time directions''  propagators $G^+=\left(\overline{Q\xi};\widetilde{Q\xi} ;t \right)$ and 
$G^-\left(\widetilde{Q\xi};\overline{Q\xi} ;t \right)$, for which we consider also related  Fourier transforms (see SM))
\begin{multline}
	G^+\left(\overline{Q\xi};\widetilde{Q\xi} ;t \right)\equiv 
	\left\langle \overline{Q}+\frac{\overline{\xi}}{2} 
	\left|e^{{\rm i}\hat{H}t_{\rm c}}\right| 
	\widetilde{Q}-\frac{\widetilde{\xi}}{2}  \right\rangle 
	\nonumber\\
	F^+\left(\overline{Q\xi};\widetilde{Q\xi} ;\omega \right)\equiv 
	\int {\rm d} t \, \left\langle \overline{Q}+\frac{\overline{\xi}}{2} 
	\left|e^{{\rm i}\hat{H}t_{\rm c}}\right| 
	\widetilde{Q}-\frac{\widetilde{\xi}}{2}  \right\rangle  e^{-{\rm i} \omega t} \\
	=2\pi 	\left\langle \overline{Q}+\frac{\overline{\xi}}{2}  
	\left|\delta \left( \omega- \hat{H}\right) e^{-\beta \hat{H}} \right| 
	\widetilde{Q}-\frac{\widetilde{\xi}}{2}  \right\rangle \;,
\end{multline}
and 
\begin{multline}
	G^-\left(\widetilde{Q\xi};\overline{Q\xi} ;t \right)\equiv 
	\left\langle \widetilde{Q}+\frac{\widetilde{\xi}}{2} 
	\left|e^{{-\rm i}\hat{H}t^*_{\rm c}}\right| 
	\overline{Q}-\frac{\overline{\xi}}{2}  \right\rangle  
	\nonumber\\
	F^-\left(\widetilde{Q\xi};\overline{Q\xi} ;\omega \right)\equiv 
	\int {\rm d} t \, \left\langle \widetilde{Q}+\frac{\widetilde{\xi}}{2} 
	\left|e^{{-\rm i}\hat{H}t^*_{\rm c}}\right| 
	\overline{Q}-\frac{\overline{\xi}}{2}  \right\rangle e^{{\rm i} \omega t} \\
	=  2 \pi  
	\left\langle \widetilde{Q}+\frac{\widetilde{\xi}}{2} 
	\left|\delta \left( \omega - \hat{H}\right) e^{-\beta \hat{H}}\right| 
	\overline{Q}-\frac{\overline{\xi}}{2}  \right\rangle 
\end{multline}

 As the Weyl symbols of operator $\hat{\rho}$ does not depend on momentum, then 
 we can integrate over $\overline{P}$, $\widetilde{P}$, $\overline{\xi}$, $\widetilde{\xi}$, so  the 
 $\overline{\xi}$ and $\tilde{\xi}$ have to be equal to zero due to arising $\delta(\xi)$ (see Eqs.~\ref{CCFA2},\ref{CCFA3}). 
 \begin{multline}
 S(k, \omega)=(2\pi)^{-12N}\hspace{-4pt} 
 \int\hspace{-3pt} {\rm d}\overline{Q} \, {\rm d}\widetilde{Q}
 \rho(\widetilde{Q},k)\rho(\overline{Q},k)
 F\left(\overline{Q };\widetilde{Q } ;\omega;  \right) 
 	\label{dddt6}
 \end{multline}	 
 where 
 \begin{multline}
 F\left(\overline{Q };\widetilde{Q } ;\omega  \right) 
 =\int {\rm d} t e^{-{\rm i}\omega t}  
 G^+\left(\overline{Q0};\widetilde{Q0} ;t \right)
 G^-\left(\widetilde{Q0};\overline{Q0} ;t \right)
\label{ddd7}
 \end{multline}

\section{Heisenberg--Wigner path integral representation} 
\begin{figure}[!h] 
	\centering
	\vskip 2mm
	\includegraphics[width=0.85\columnwidth,clip=true]{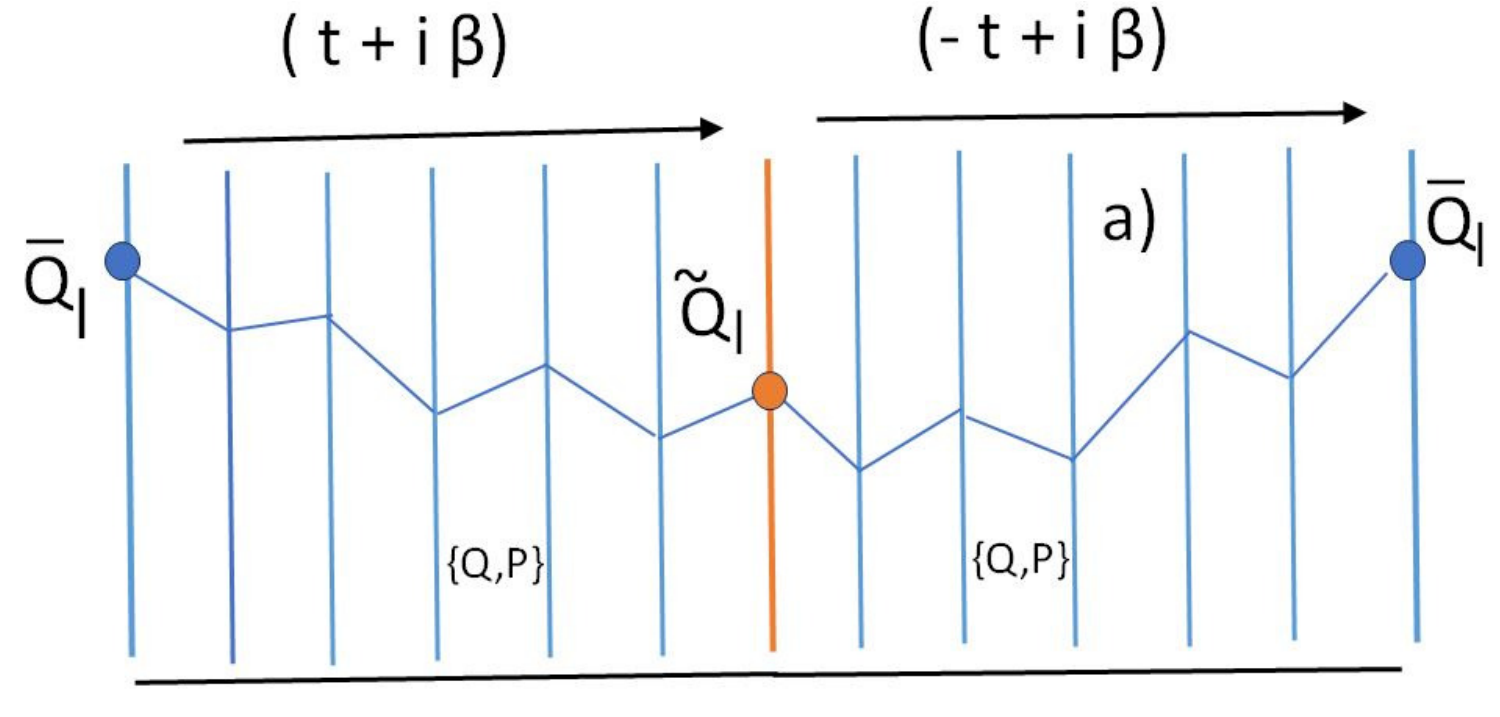} \\
	\includegraphics[width=0.85\columnwidth,clip=true]{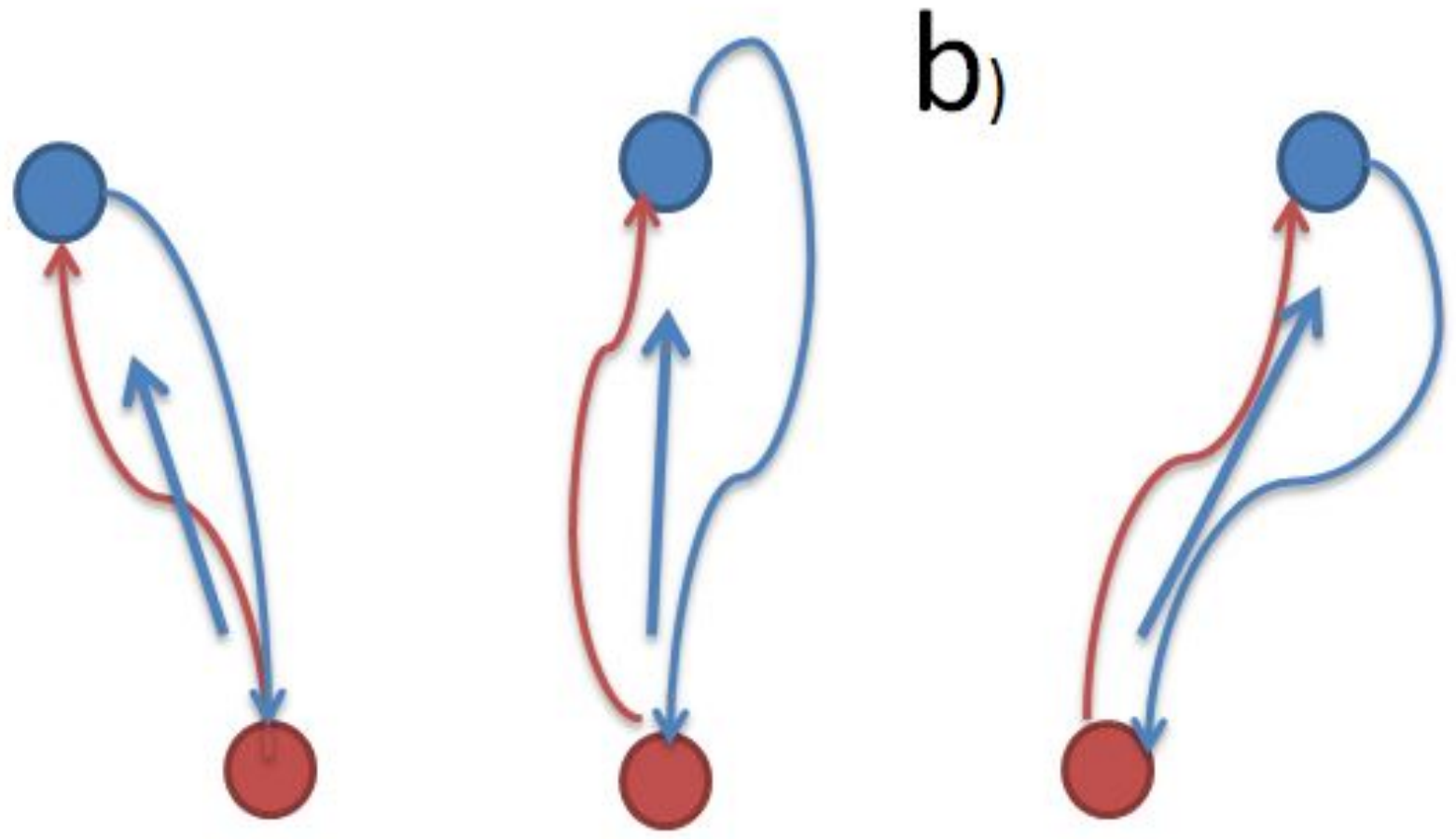}			
	\caption{(Color online)  Panel a) A schematic illustration of paths 
		describing  the electron pairs in path integral representation. 
		Panel b). Symbolic example of the three electron  pairs in the phase 
		space. Paths boundary conditions are  denoted by filled circles
		$\overline{\boldsymbol Q}_l$ and $\widetilde{\underline{ Q}}_l $.  
		Arrows illustrate correlation in the ``size'' 
		and ``spacial orientation ''  of electron pairs 
		resulted to Bose -- Einstein -- like attraction. 
		\label{correlationc}
	}
\end{figure}

The primary problem of calculation 	$S(k, \omega)$  is that the operators of kinetic $\hat K$   and potential $\hat U$   
energies  do not commute; hence, an exact explicit 
analytical formulation for the matrix elements remains unknown.  Nonetheless, this problem can be solved utilizing 
a path integral methodology \cite{feynmanquantum} predicated on the semi-group condition 
$\exp(\kappa\hat{H}) = \exp(\kappa\hat{H}/M) \times \dots \times \exp(\kappa\hat{H}/M)$ $(\kappa = t_{\rm c}^{*}/M$, 
for any positive integer $M$ ). For a better understanding 
the mathematical structures of  path integral representation of propagators  
the product $\left\langle \overline{Q}+\frac{\overline{\xi}}{2} 
\left|e^{{\rm i}\hat{H}t_{\rm c}}\right|
\widetilde{Q}-\frac{\widetilde{\xi}}{2}  \right\rangle 	
\left\langle \widetilde{Q}+\frac{\widetilde{\xi}}{2} \left|e^{-{\rm i} \hat{H}t^*_{\rm c}}\right|
\overline{Q}-\frac{\overline{\xi}}{2}  \right\rangle$
is  illustrated in symbolic form by the Fig.~\ref{correlationc} at $\overline\xi=0$  and $\tilde{\xi}=0 $ for simplicity (see also SM).  

After integration over the time the matrix elements in path integral approach can be presented in following form (see SM)
\begin{multline}
	F^+\left(\overline{Q}; \widetilde{Q}; \omega \right)=
    \int \hspace{-3pt} {\rm d} t 
	\left\langle \overline{Q}+\frac{\overline{\xi}}{2} \left|e^{{\rm i}\hat{H}t_{\rm c}^{*}}\right| 
	\widetilde{Q}-\frac{\widetilde{\xi}}{2}  \right\rangle  e^{-{\rm i} \omega t}|_{\overline{\xi}=0, \widetilde{\xi}=0} \\
	=2\pi  \left(\frac{1}{2\pi}\right)^{3NM}  
	\int \hspace{-3pt} {\rm d} P
	\delta (\omega-H(P,Q) \,W^+( \overline{Q}; \widetilde{Q})  
	\label{dt6}
\end{multline}	
where  $H(P,Q)=\sum_{j=1}^{M} H(P_j,Q_j)/M$ is the Hamiltonian function 
of the phase space trajectory with \textbf{boundary conditions} $\overline{Q}$ and $\widetilde{Q}$ and 
 described by the vector $\{ PQ \} $; 
$Q=\{Q_1 , \dots , Q_{M}\}$,  $P=\{P_1 , \dots , P_{M}\}$ 
of $3NM$--dimensional vectors, 
$H(P_j,Q_j)= \left\langle P_j|P_j \right\rangle/2m + U(Q_j) $ is  the Hamiltonian function  at a given $j$ 
($j=1,\dots,M$) ( see Fig.~\ref{correlationc} a) and b) ). 
Similarly we can get the presentation for $F^-\left(\widetilde{Q};\overline{Q} ;\omega \right)   $ 
(compare with $F^+$) 
\begin{multline}
	F^-\left(\widetilde{Q};\overline{Q} ;\omega \right) \\
	=2\pi  \left(\frac{1}{2\pi}\right)^{3NM}  
	\int \hspace{-3pt} {\rm d} P
	\delta (\omega-H(P^{\prime},Q^{\prime}) \, 	W^-\left(\widetilde{Q};\overline{Q}  \right) . 
	\label{dt7}
\end{multline}

Here (see SM ) we expressed the $F^+\left(\overline{Q}; \widetilde{Q}; \omega \right)$ 
and $F^-\left(\widetilde{Q};\overline{Q} ;\omega \right)$ 
through the inverse Fourier transform of the Weyl symbols of $\hat{H}$ being the Hamilton function $H(P,Q)$ and get  
the expressions  $F^{\pm} \sim \int \text{d}P\delta(\omega - H(P, Q)) W^{\pm}$, where $W^{\pm}$ are functionals depending 
on paths described by vectors $ \{PO\}$. 

The $W^+( \overline{Q}; \widetilde{Q})  $ is the path intagral representation of the Wigner functional. 
We use the antisymmetrized generalization of the Wigner functional in explicit form  \\
$W^+( \overline{Q}; \widetilde{Q}) \approx 
 \frac{\tilde C(M)}{Z(\beta)N!} 	\\ 
\times \exp\Bigl[ - \sum\limits_{j = 1}^{M}  
\pi | \eta_j|^2 - U(\overline{Q}; \widetilde{Q} ;\{\zeta\} ) \Bigr] 
\exp\Biggl\{ \frac{M}{4 \pi} \sum\limits_{j = 1}^M  \langle {\rm i } \boldsymbol P_j | {\rm i } \boldsymbol P_j   \rangle \Biggr\} 
	\nonumber\\
\times\prod_{l=1}^N \exp \{-{\pi} \left|\overline{\boldsymbol Q_l}-\widetilde{\underline{Q}_l} \right|^2\}  \,	
\mathrm{det} \|\phi^{kt} \bigl\|_1^{N/2} \mathrm{det}\bigr\|\phi^{kt} \|_{N/2+1}^{N} \\$
where $\phi^{kt} =  \exp \{-{\pi} \left|\overline{\boldsymbol Q}^k-\overline{\boldsymbol Q}^t \right|^2\} $,  
$\eta_j = \zeta_{j+1} - \zeta_j  $,   $\zeta_j  $  form closed path in path integral,  
$\boldsymbol P_j \approx P_j - {\rm i}(-1)^j\frac{1}{2M} \frac{\partial  U_j }{2\partial \zeta_j}$ 
 and   we assume the equal numbers ($N/2$) of fermions with the same spin projection, which results to the product of determinants  
(see SM  for more details ). 
In a similar manner, we can obtain the presentation for $W^-\left(\widetilde{Q};\overline{Q}  \right) $. 

We  remind a short-hand notations $\overline{PQ}$ for phase space coordinates for electron pairs, 
$Q_l  \equiv \{ \boldsymbol Q_l $, $\underline{ Q}_l \}$, 
$P_l  \equiv \{ \boldsymbol  P_l$, $ \underline{ P} \}$ , 
which are  vectors of coordinates and momenta 
at ``inital time'' $t=0$. 
Analogously  for ``current time''  we use notation 
$\widetilde{Q}_l  \equiv \{ \widetilde{\boldsymbol Q}_l$, $\underline{ \widetilde{Q}}_l \}$ and 
$\widetilde{P}_l  \equiv \{ \widetilde{ \boldsymbol P}_l$, $\underline{ \widetilde{ P}}_l \}$. 
In symbolic form presented by the Fig.~\ref{correlationc} b) the bold $\overline{\boldsymbol Q}$ 
at ``initial  time '' are red filled circles, while blue ones at ``current  time'' are $\underline{ Q} $ .  
Trajectories are shown by red and blue lines described by $W^+$ and $W^-$. 
The constant $\tilde{C}(M)$ and partition function $Z(\beta)$  are eliminated in Monte Carlo computations.

 \section{Effevtive interaction of Cooper pairs}\label{wpint} 
The  product 
$W^+( \overline{Q}; \widetilde{Q}) \,  W^-\left(\widetilde{Q};\overline{Q}  \right) \equiv \bar W\left(\overline{Q};\widetilde{Q} \right) $ 
describes  EPs  $ \{ \overline{ \boldsymbol Q_l}, \,\widetilde{\underline{Q}_l} \}$ with two bounded electrons 
$\overline{ \boldsymbol Q_l}$ and $\widetilde{\underline{Q}_l} $ (l=1,\dots, N)  and opposite spins  respectively. 
In addition to account for equal and opposite momenta in each EPs and effective  interaction of  EPs 
we are going to follow the article  \cite{attard2022new} by introducing  the additional factors 
$\exp (-\pi |( \overline{\boldsymbol Q}_k - \underline{\overline{Q}}_k)- (\overline{\boldsymbol Q}_t - \overline{\underline{Q}}_t ) |^2) $ 
 to $ \bar W\left(\overline{Q};\widetilde{Q} \right)$ 
arising from integration over equal opposite momenta in each of two electrons in each of two EPs (four particle effective interaction ). 
 \begin{multline}
 	\boldsymbol W\left(\overline{Q};\widetilde{Q} \right) 
 	\approx  \bar W\left(\overline{Q};\widetilde{Q} \right)  \\
 	\times  \prod_{k,t} \exp (-\pi |( \overline{\boldsymbol Q}_k - \underline{\overline{Q}}_k)- (\overline{\boldsymbol Q}_t - \overline{\underline{Q}}_t ) |^2)  \\
 	\label{chi0}
 \end{multline}
From physical point of view this factor describes an effective  interaction of Cooper pairs by 
pseudopotential $\Phi_{kt}$ defined by \\  
$\exp(-\Phi_{kt})=  \exp(-\pi |( \overline{\boldsymbol Q}_k - \underline{\overline{Q}}_k)- (\overline{\boldsymbol Q}_t - \overline{\underline{Q}}_t ) |^2)$ 
 
 So the final generalization of UEG Wigner functional $\boldsymbol W\left(\overline{Q};\widetilde{Q} \right) $ 
 accounts for the equal opposite momenta and spin of bound electrons in electron pairs. 
 A schematic illustration of  Cooper pairs in path integral representation is shown by the Fig.~\ref{correlationc} (Panel a)   
 in Heisenberg --Wigner representation. 
 
Symbolic representation of the three Cooper pairs is shown in Panel b).
The expression  
$\exp(-\Phi_{kt})=  \exp(-\pi |( \overline{\boldsymbol Q}_k - \underline{\overline{Q}}_k)- (\overline{\boldsymbol Q}_t - \overline{\underline{Q}}_t ) |^2)$ 
provides correlation in the ``size'' and ``spacial orientation ''  (shown by arrows ) 
and, as consequence, Bose -- Einstein --  like attraction due to minimum of pseudopotential $\Phi_{kt}$
for  any two nearly identical EPs \cite{attard2022new}. 
 
For two Cooper pairs the ``phase'' can be defined by 
scalar prodyct $\cos \phi_{k.t} = <(\overline{\boldsymbol Q}_k - \overline{\underline{Q}}_k)|(\overline{\boldsymbol Q}_t - \overline{\underline{Q}}_t )>/
|(\overline{\boldsymbol Q}_k - \overline{\underline{Q}}_k)||(\overline{\boldsymbol Q}_t - \overline{\underline{Q}}_t )|$ and can be considered 
as degree of freedom related to local order parameter. 
From mathematical and physical points of  views products of these exponents provides 
coherent correlation  of Cooper pairs ``phases'', 
while the Heisenberg representation describes there quantum dynamics. 
According to Kubo formula Eq.~\ref{INI} and  Eq.~\ref{ksii} coherent correlation in spacial orientation of  electron pairs  
may strongly affects  polarization and conductivity of the plasma media in UEG. 

The obtained local order parameter $\phi_{k.t}$ resembles the local superconducting order parameter describing the phases 
of an effective “bosonic”  model  Hamiltonian of the quantum XY model \cite{swanson2014dynamical}, where 
the quantum superconductor-insulator phase transitions occurs when long-range phase coherence is lost. 
As explicitly the delta function in real part of the superconductor dynamic conductivities in PIMC simulations \cite{swanson2014dynamical} 
has not be directly detected, so to prove appearance of superconductivity the  additional analysis has been carried out.  
 
In literature the  pair attractive and repulsive  pseudopotentials in configuration space 
for weakly degenerated Bosons and Fermions were derived  in  
\cite{huang1963statistical} as consequences of Bose -- Einstein  and Fermi -- Dirac statistics. 
An alternative approach in the phase space  to derive attractive and repulsive (reproducing Pauli blocking of fermions ) pseudopotentials 
has been developed in \cite{larkin2017pauli,larkin2017peculiarities}.  

\section{Heisenberg-Wigner  path integral Monte Carlo  simulations}  
Paths in path integral representation of $\tilde{S}(|k|, \omega)$ can be considered as 
a stationary random processes with a generalized distribution defined by propagators \\ 
$\left\langle \overline{Q}  \left|e^{{\rm i}\hat{H}t_{\rm c}}\right|\widetilde{Q} \right\rangle  	
\left\langle \widetilde{Q} \left|e^{-{\rm i} \hat{H}t^*_{\rm c}}\right| \overline{Q}  \right\rangle$. 
According to the cross-cor\-re\-lation theorem or as well the Wiener--Khinchin theorem  
\cite{wiener1930generalized,khinchin1938theory,ziemer2006principles,strichartz2003guide}, 
for a stationary random process 
the expected value of the Fourier transform of a corresponding correlation function can be expressed through  
the expected value of random process spectral density. 
We will use the generalization of this theorem to consider 
the path integral representation of $S(k,\omega)$, which is the   
Fourier transform of  
$G^+\left(\overline{Q0};\widetilde{Q0} ;t \right) G^-\left(\widetilde{Q0};\overline{Q0} ;t \right) $ 
(see Eq.~\ref{dt6} and Eq.~(\ref{dt7})). 

Let us consider Wigner representation of $F\left(\overline{Q };\widetilde{Q } ;\omega;  \right)$ 
through the path integrals and Hamiltonian 
functions (Eq.~(\ref{ddd7}))  (see also SM):
\begin{strip}
\begin{multline}
  F\left(\overline{Q };\widetilde{Q } ;\omega;  \right) 
  =\int {\rm d} t e^{-{\rm i}\omega t}  
  G^+\left(\overline{Q0};\widetilde{Q0} ;t \right)
  G^-\left(\widetilde{Q0};\overline{Q0} ;t \right) \\ 
= \frac{1}{4 \pi} 
\int {\rm d} \omega_+ \, \int {\rm d} \omega_- \, \delta(\omega-\omega_+)   
F^+\left(\overline{Q0 };\widetilde{Q0 } ;(\omega_+ + \omega_-)/2 \right)  
F^-\left(\widetilde{Q0 };\overline{Q0 } ; (\omega_+ - \omega_-)/2 \right) 
\nonumber\\ 
=\frac{1}{4 \pi} 
2\pi \left(\frac{1}{2\pi}\right)^{3NM} \int {\rm d} \omega_- \, 
\int \hspace{-3pt} {\rm d} (PQ)  
\delta ((\omega + \omega_-)/2 -H(P,Q)) \,  W^+((PQ); \overline{Q}; \widetilde{Q}) 
\nonumber\\
{} \times  2\pi  \left(\frac{1}{2\pi}\right)^{3NM}  
\int \hspace{-3pt}  {\rm d} (PQ)^{\prime}  
\delta ((\omega - \omega_-)/2 -H(P^{\prime},Q^{\prime})) \, W^-((PQ)^{\prime};  \widetilde{Q}, \overline{Q}). 
\nonumber\\
=2\pi  \left(\frac{1}{2\pi}\right)^{6NM}  
\int \hspace{-3pt} {\rm d} (PQ) {\rm d} (PQ)^{\prime} 
\delta (\omega-(H(P,Q)+H(P^{\prime},Q^{\prime})))  \, 
W^+((PQ); \overline{Q}; \widetilde{Q}) W^-((PQ)^{\prime};  \widetilde{Q}, \overline{Q}),
\end{multline}
\end{strip}
where $\omega_1=(\omega_+ + \omega_-)/2$, $\omega_2=(\omega_+ - \omega_-)/2$, the Jacobian 
of the transformation $(\omega_1, \omega_2)\to (\omega_+, \omega_-)$ is 1/2 and we used 
the integral representation of the $\delta$-function 
$\int \text{d}\tilde{t} e^{-i\tilde{t}(\omega - \omega_1 -\omega_2)} = 2\pi\delta(\omega - \omega_+)$.  
Here we used the convolution of delta-functions $\int\delta(x - y)\delta(-x -z)dx = \delta(y + z)$.  
The sum $H(P,Q)+H(P^{\prime},Q^{\prime})$ is the Hamilton function of the whole  phase space path 
(see Fig.~1). 

For an isotropic system after averaging over orientations of $k$ of the product 
$\rho^*(k,\overline{ Q}) 	\rho(k,\widetilde{ Q}) $ in Eq.~\ref{CCFA2}   we have for Cooper pairs  
the final expressions for $S_{\rho\rho}(|k|, \omega)$ and $\tilde{\varsigma}_{\nu,\mu}(|k|, \omega)$ 
\begin{strip}
		\centering
	\begin{multline}
			\notag 
			\tilde{S}_{\rho\rho}(|k|, \omega)  
			= \frac{8 \pi^3	}{(2\pi)^{6N} N Z }  \exp\left( \frac{\omega}{2} \right) 
			\int \hspace{-3pt} {\rm d} (PQ) {\rm d} (PQ)^{\prime} 
			\int\hspace{-3pt} {\rm d}\overline{Q} \, {\rm d}\widetilde{Q} 
			\delta (\omega-(H(P,Q)+H(P^{\prime},Q^{\prime}))) 	 
			\boldsymbol W\left(\overline{Q};\widetilde{Q} \right)  \,  \\
			{} \times \sum_{i,j} (
			\frac{\sin (|k||(\widetilde{\boldsymbol Q}_j-\overline{\boldsymbol Q}_i)| )}  
			{|k||(\widetilde{\boldsymbol Q}_j-\overline{\boldsymbol Q}_i)|}
			+\frac{\sin (|k||((\underline{ \widetilde{Q}}_j-\overline{\underline{Q}}_i)| ) } 
			{|k||((\underline{ \widetilde{Q}}_j-\overline{\underline{Q}}_i)|} +
			\frac{\sin (|k||(\overline{ \boldsymbol Q}_j-\widetilde{\underline{Q}}_i)| )}  
			{|k||(\overline{\boldsymbol Q}_j-\widetilde{\underline{Q}}_i)|}
			+\frac{\sin (|k||((\underline{ \overline{Q}}_j-\widetilde{\boldsymbol Q}_i)| ) } 
			{|k||((\underline{ \overline{Q}}_j-\widetilde{\boldsymbol Q}_i)|}			),  \\
	\notag
	\mbox{Re} \, \tilde{\varsigma}_{\nu,\mu}( |k|,\omega) = 
	\frac{16 \pi^4 \tilde{\rho} \omega  \sinh (\omega/2) }{(2\pi)^{6N} N Z } 
	\int \hspace{-3pt} {\rm d} (PQ) {\rm d} (PQ)^{\prime} 
	\int\hspace{-3pt} {\rm d}\overline{Q} \, {\rm d}\widetilde{Q} 
	\delta (\omega-(H(P,Q)+H(P^{\prime},Q^{\prime}))) 	\boldsymbol W\left(\overline{Q};\widetilde{Q} \right)  \, \\
	{} \times \sum_{i,j} (
	\widetilde{\boldsymbol Q}_j\overline{\boldsymbol Q}_i 
	\frac{\sin (|k||(\widetilde{\boldsymbol Q}_j-\overline{\boldsymbol Q}_i)| )}  
	{|k||(\widetilde{\boldsymbol Q}_j-\overline{\boldsymbol Q}_i)|}
	+\underline{ \widetilde{Q}}_j\overline{\underline{Q}}_i 
	\frac{\sin (|k||((\underline{ \widetilde{Q}}_j-\overline{\underline{Q}}_i)| ) } 
	{|k||((\underline{ \widetilde{Q}}_j-\overline{\underline{Q}}_i)|} +
	\overline{ \boldsymbol Q}_j \widetilde{\underline{Q}}_i 
	\frac{\sin (|k||(\overline{ \boldsymbol Q}_j-\widetilde{\underline{Q}}_i)| )}  
	{|k||(\overline{\boldsymbol Q}_j-\widetilde{\underline{Q}}_i)|}
	+\underline{ \overline{Q}}_j\widetilde{\boldsymbol Q}_i 
	\frac{\sin (|k||((\underline{ \overline{Q}}_j-\widetilde{\boldsymbol Q}_i)| ) } 
	{|k||((\underline{ \overline{Q}}_j-\widetilde{\boldsymbol Q}_i)|}	
	). 					
	\end{multline}
\end{strip}

\begin{equation}
	\mbox{Im}\tilde{\varsigma}_{\nu,\mu}(|k|,\omega) = 
	-\frac{1}{\pi} \mbox{P} \int {\rm d} \omega^\prime \frac{\mbox{Re}\, \tilde{\varsigma}_{\nu,\mu}(|k|,\omega) 
	}{\omega^\prime - \omega}. 
	\label{ksii}
\end{equation}	
Here \mbox{P} denotes the Cauchy principal value of an integral. 
The last equation is the consequence of the Kramers--Kronig relations and equation 
$
\frac{\partial^2 }{\partial {k_{\nu}}\partial {k^\prime_{\mu}}} \mbox{Im}\tilde{\chi}(k,k^{\prime} ,\omega)=
-\frac{1}{\pi} \mbox{P} \int {\rm d} \omega^\prime 	\frac{
	\frac{\partial^2 }{\partial {k_{\nu}}\partial {k^\prime_{\mu}}} \mbox{Re}\tilde{\chi}(k,k^{\prime},\omega) } 
{\omega^\prime - \omega}.
\label{chi0}
$ 

According to the  Wiener--Khinchin theorem 
$S(|k|,\omega)$) can be obtained via a WPIMC simulation 
of random paths in the phase space  with the probability defined by  
$\boldsymbol W\left(\overline{Q};\widetilde{Q} \right) $.  
These trajectories 
are non- classical and do not satisfy  Hamiltonian equations . 
Calculations of the Hamiltonian function for each random path due to the 
delta functional $\delta (\omega-(H(P,Q)+H(P^{\prime},Q^{\prime})))$ 
allows to calculate, for example  $S_{\rho\rho}(|k|, \omega)$ , 
as averaged over paths \textbf{histogram} of the sum $\sum_{i,j}$ as function of  $\omega$.  

To calculate quantum density of state of UEG model of Cooper pairs system we are going to use the Wigner phase space path integral 
representation of quantum density of states (DOS)  \cite{filinov2025wigner} 
\begin{multline}
g(E)=\mbox{Tr}\{\delta(E\hat{\rm I }-\hat{H})\hat{ \rm I}\}=\mbox{Tr}\{\delta(E\hat{\rm I }-\hat{H})\exp( E\hat{\rm I }-\hat{H}) \} \\
=\frac{1}{2\pi} \int \hspace{-3pt} {\rm d} \omega \mbox{Tr}\{  \exp \rm i \omega \big(E\hat{ \rm I } -\hat{H} \big) \exp( E\hat{\rm I}- \hat{H}) \} \\ 
=\exp (E) 
\int \hspace{-3pt} {\rm d} (PQ) 
\int\hspace{-3pt} {\rm d}\overline{Q} \, {\rm d}\widetilde{Q} 
\delta (E-H(P,Q)) 	\boldsymbol W\left(\overline{Q};\widetilde{Q} \right)  \, \\
\nonumber
\label{wdt1}  
\end{multline} 

To calculate $ S(|k|,\omega)$) the Markovian chains of particle configurations 
were generated in a standard Monte Carlo cell with periodical boundary condition 
using the Metropolis algorithm (see SM  for  details). 
From $10^6$ to $3\times 10^6$ equilibrium configurations of 300, 600 and 900 particles represented 
by twenty and forty ``beads'' were used to calculate average values. 
The convergence and statistical error of the calculated functions were tested by increasing the number of particles and beads 
as well as the length of the Markovian chain. 
The statistical error of the WPIMC calculations practically coincides with the amplitude of small oscillations 
of the functions presented in Figures below.  

\section{Results of WPIMC simulations}\label{sec9} 
To demonstrate our approach, we present density of state, as well as the real and imaginary parts of the dynamic conductivity $\sigma$
for ensemble of Cooper pairs in the model of strongly coupled UEG 
with the coupling parameter  (the ratio of average potential energy to average kinetic one) being of the order of unity. 
The density of plasma medium is characterized by the Brueckner parameter $r_s=a/a_B$ 
defined as the ratio of the mean distance between electrons $a=\left[3/(4 \pi \tilde{\rho}) \right]^{1/3}$ 
to the Bohr radius $a_B$. 

The selection of parameters corresponds to a physically interesting region of a strongly coupled 
and moderately degenerate plasma (the coupling and degenerate parameters are about unity and 
as well the  reduced temperature  $\theta = T/E_F \approx1$, with $E_F$ being the Fermi energy). 

\begin{figure}[!h] 
	\centering
	\vskip 2mm
	\includegraphics[width=0.85\columnwidth,clip=true]{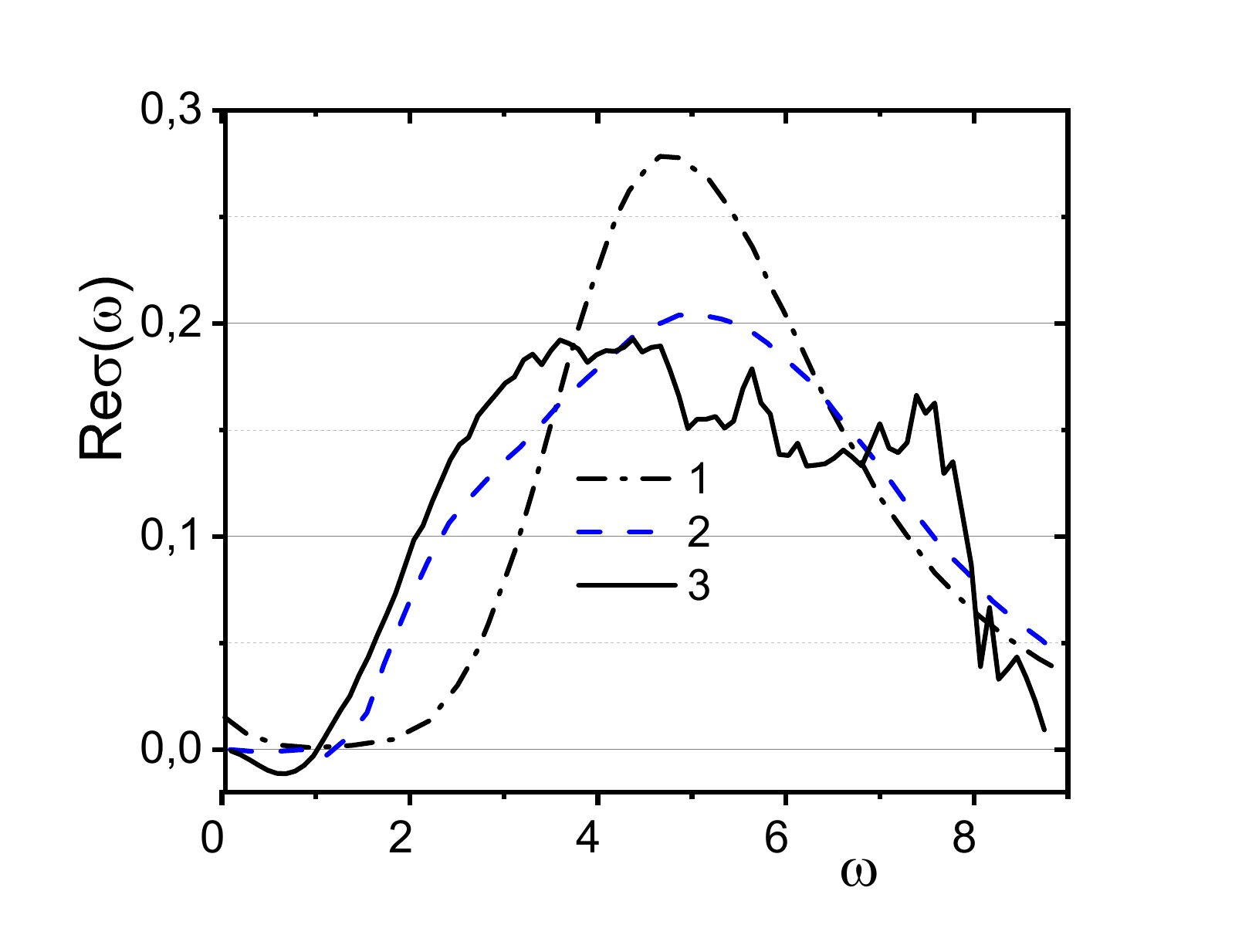}
	\caption{(Color online) 
The real part of the dynamic conductivities of superconductor (line1), insulator  (line2) of model \cite{swanson2014dynamical} 
and WPIMC calculaions (line 3 at $ r_s\gg |k|\approx 0.05 $)  of the UEG Cooper pairs model in arbitrary units. 
The statistical error of the WPIMC calculations practically coincides with the amplitude of small oscillations. 		
		\label{sg0}
	}
\end{figure}

Under such physical conditions any analytical estimations and approximations are not reliable due to the absence of small physical parameters, 
so the comparison of the obtained WPIMC results with available independent numerical PIMC simulation is necessary. 
In \cite{swanson2014dynamical} quantum Monte Carlo calculations of  the dynamical conductivity 
across clean and disorder-driven superconductor-insulator transitions 
(SITs) has been carried out in the frame of 
an effective “bosonic” model  Hamiltonian of the disordered quantum XY model, where the relevant degrees of freedom 
are the phases being the local superconducting order parameter.
The Fig.~\ref{sg0} allows qualitative comparison of the real part of the dynamic conductivity obtained by  
WPIMC calculations (line 3) and analogous ones (lines 1, 2)  of the \cite{swanson2014dynamical}. 
Explicitly the delta function in real part of the superconductor dynamic conductivities in PIMC simulations \cite{swanson2014dynamical} 
has not be directly detected. 
Qualitative compliance of the WPIMC real part of the dynamic conductivity with those from Ref.~\cite{swanson2014dynamical}  
is evident but can not select superconductor or insulator type. Further work to overcome this problem is in progress. 

\begin{figure}[!h] 
	\centering
	\vskip 2mm
	\includegraphics[width=0.85\columnwidth,clip=true]{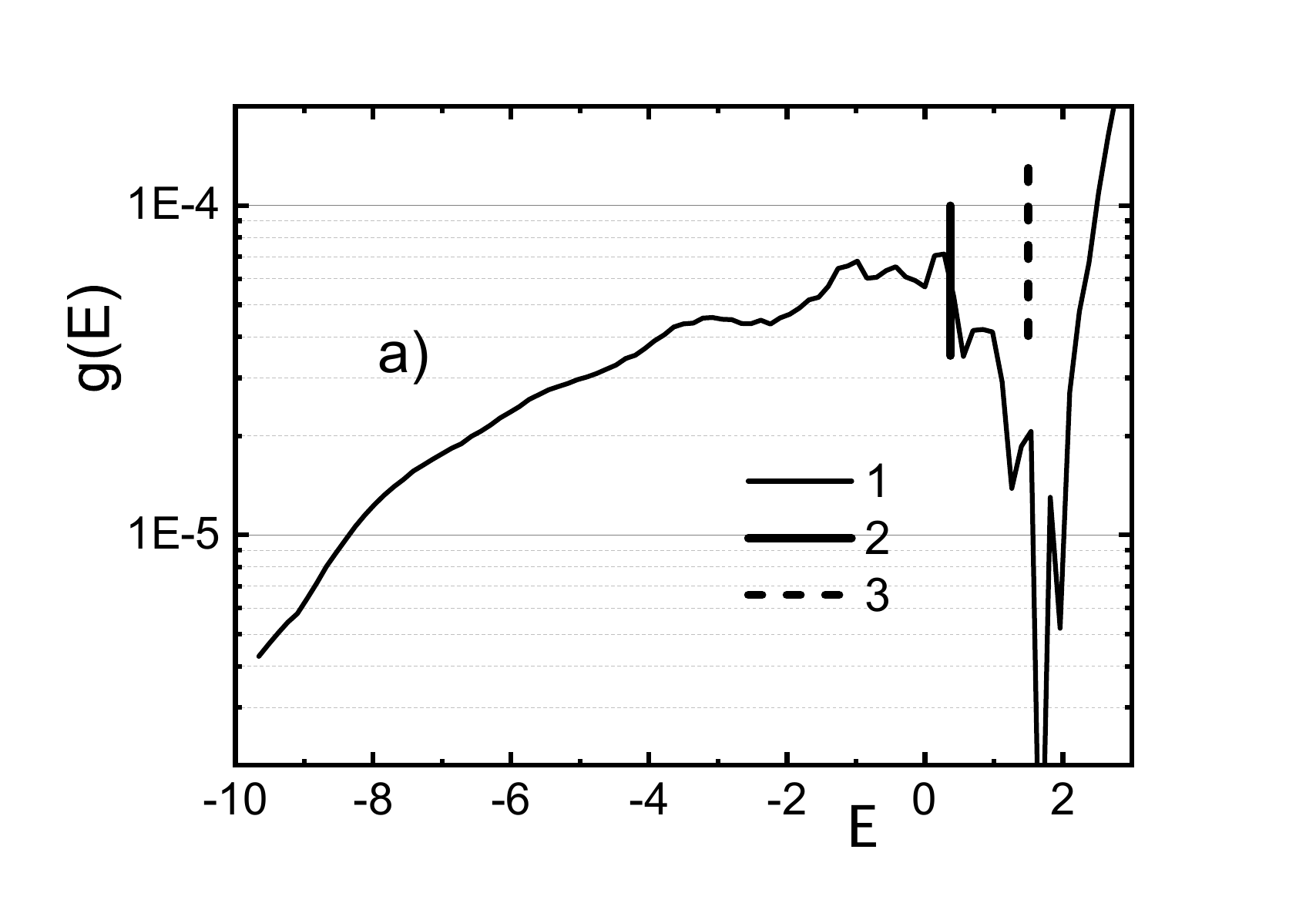}
	\includegraphics[width=0.85\columnwidth,clip=true]{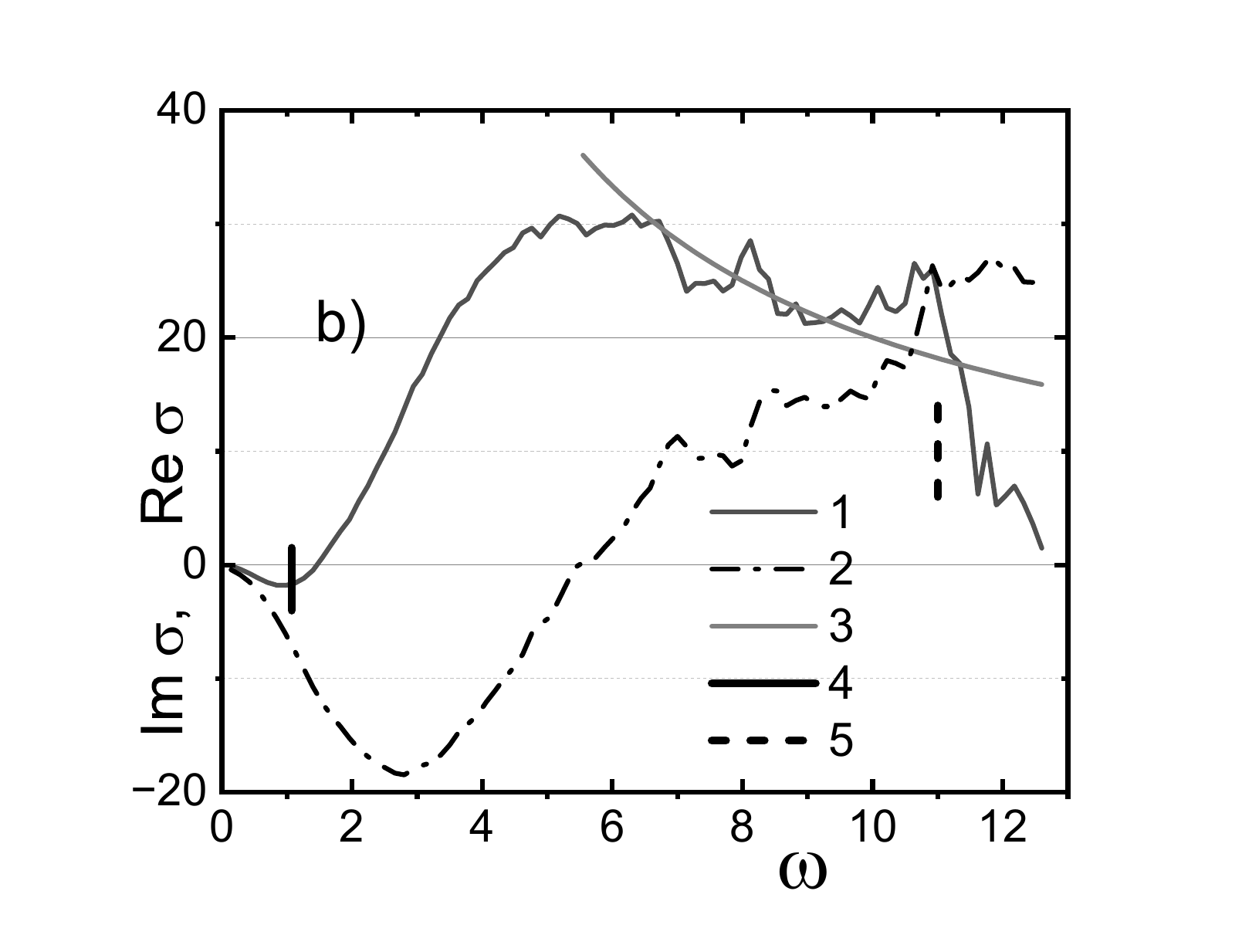}		     	
	\caption{(Color online) 
		Panel a) The density of states (in arbitrary units) of UEG Cooper pairs at $r_s=6$, $T/Ry = 0.22$, $ r_s\gg |k|\approx 0.05 $, 
		coupling parameter $\Gamma =1.5$, permittivity $\epsilon =1$, $E$ and $\omega$ are in units $T$. 
		Lines: 1 --- WPIMC calculation; 2 --- Femi Energy $E_F/T=0.36$; 3 --- statistical error (line 3).  
		Panel b) Real (line 1)  and Imagine (line 2) parts of dynamic conductivity (in arbitrary units) obtained by WPIMC. 
        Lines: 3 --- inverse frequency dependence ($\propto  \omega^{-1}$); 4 --- plasma frequency $\omega_p=1.07$; 5 --- statistical error.  
		\label{sg1}
	}
\end{figure}

The Fig.~\ref{sg1} (Panel a)) shows the single-particle density of states of UEG model Cooper pairs 
with gap or, more probably, with pseudogap in "normal" non superconductor state broken probably due to EPs random spacial disorder.
A distinction between a "gap" and ``pseudogap'' exhibit a gap in "normal" non superconductor state. 
The ``pseudogap'' continue to survive into the insulating state. 

According to BCS theory at temperatures below the critical temperature conduction electrons begin to form Cooper pairs, 
since the total energy of two free electrons is greater than the energy of a Cooper pair and they tend to group into a bound pairs  
with energy located near but lower the Fermi level (like shown by oscillations of line 1 of Fig.~\ref{sg1} (Panel a)) ) 
and results in appearance of an energy gap in density of states, what is illustrated also in the Fig.~\ref{sg1} (Panel a)) 
by line 1 presenting WPIMC calculation and line 2 showing the Fermi energy.  
In the case of an insulating or semiconducting gap there are no electrons present within it. 
Statistical error (line 3) is less than depth``pseudogap''. 

A superconducting state may not coincide with the formation of Cooper pairs due to the spacial disorder \cite{anderson1958absence} as 
electrons can become bound before electrical resistance vanishes. Due to the the spacial disorder the EPs  
can not move without any hindrance as they can in an ordered system.  
In conventional superconductors, superconductivity disappears when the temperature rises above the critical one as Cooper pairs are destroyed, while 
disorder can cause EP localization \cite{anderson1958absence}, which prevent superconductors and arising a pseudogap.  

The Fig.~\ref{sg1} (Panel b)) presents the real (line 1)  and imagine (line 2) part of dynamic conductivity obtained by WPIMC according to Kubo formula and 
the Kramers--Kronig relations. Line 3 shows inverse frequency dependence.  
Line 4 demonstrate plasma frequency, while 
line 5 characterizes statistical error. The negative values of real part of dynamic conductivity in vicinity of plasma frequency show that 
here due to the plasma oscillations electrons can move in opposite direction to the oscillating  electric field $E(t)$, while negative imaginary 
part point out on ``inductive'' character of dynamic conductivity.  At high frequency the ``capacitative'' character of dynamic conductivity prevails. 

\begin{figure}[!h] 
	\centering
	\vskip 2mm
	\includegraphics[width=0.85\columnwidth,clip=true]{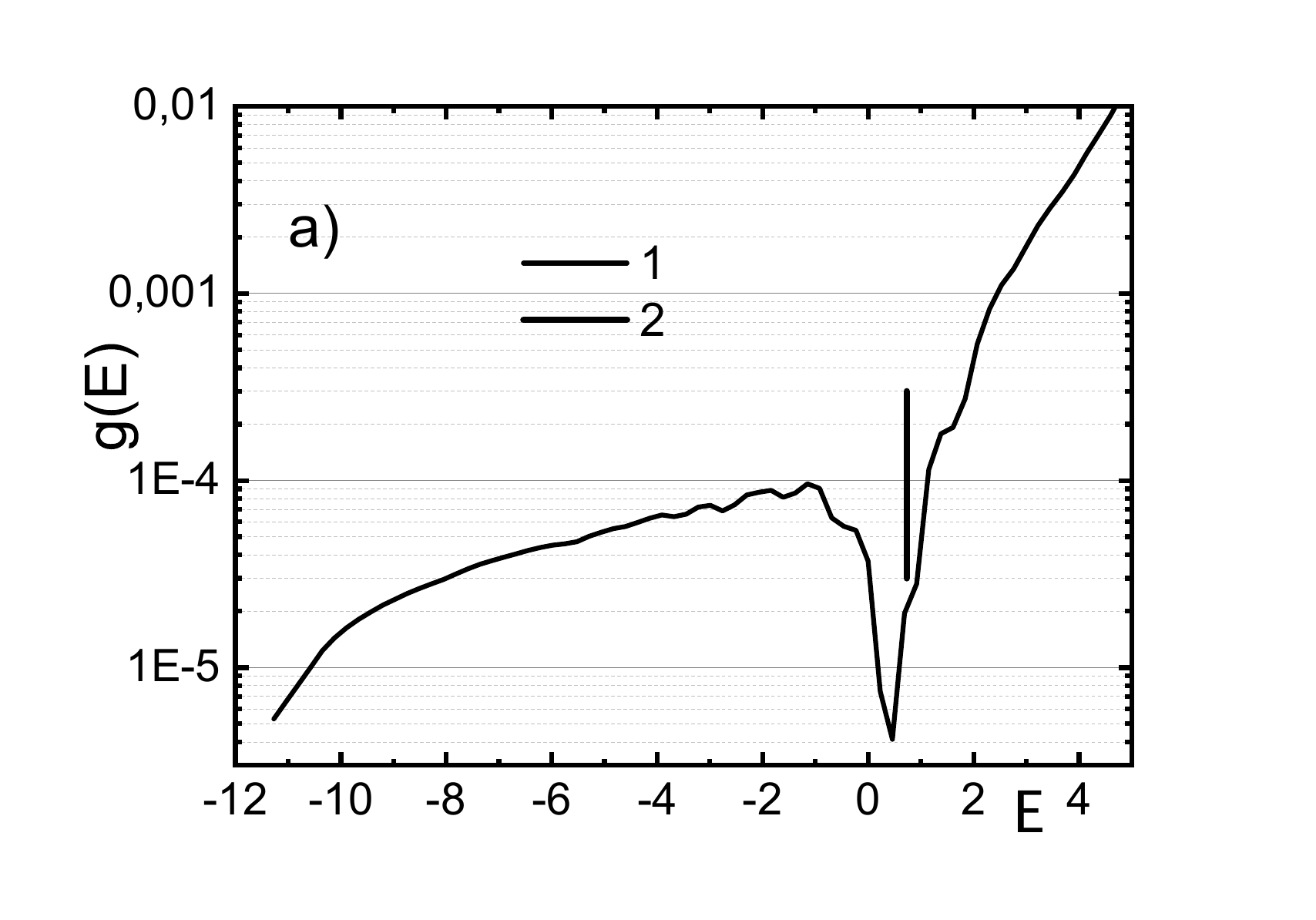}
	\includegraphics[width=0.85\columnwidth,clip=true]{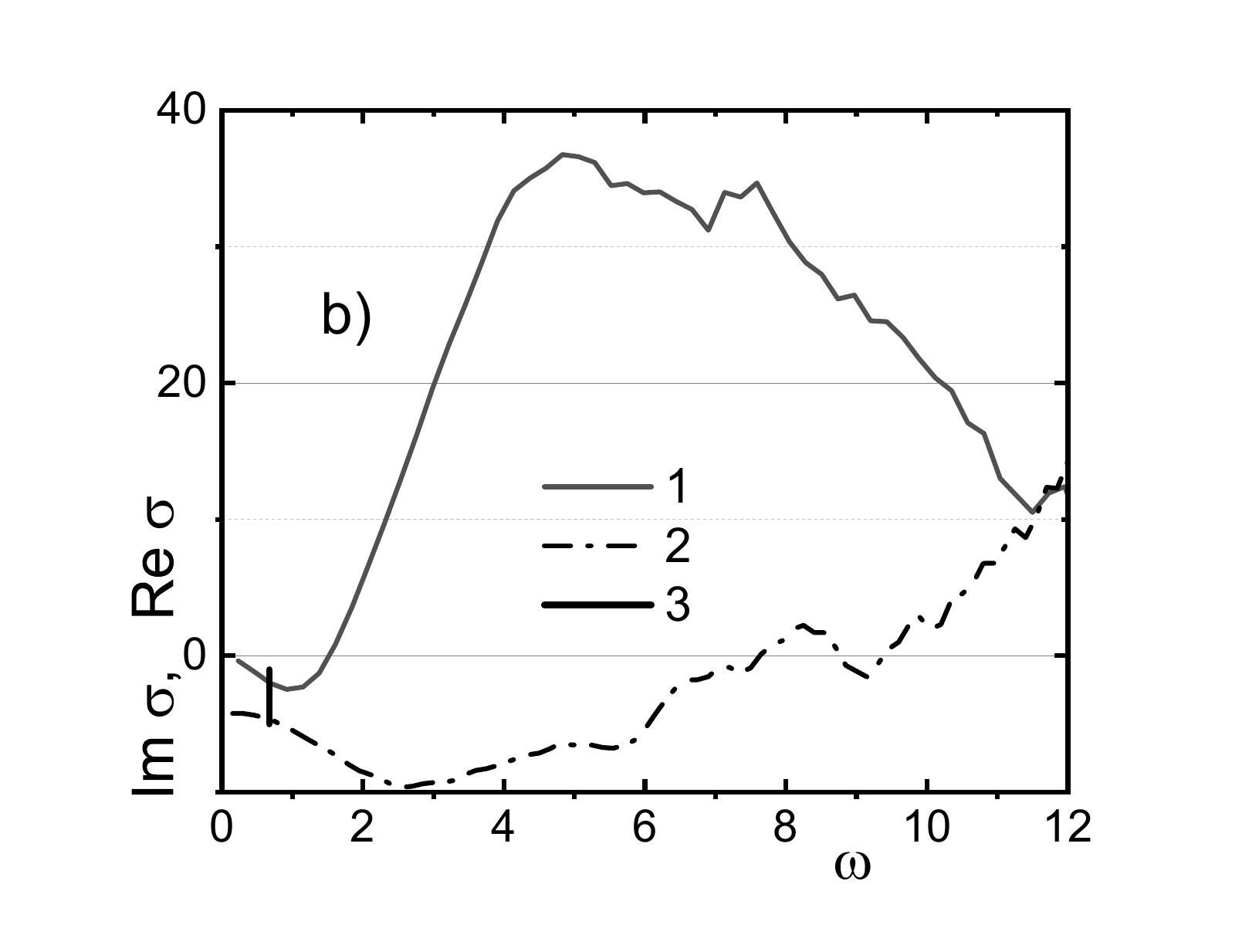}	
	\caption{(Color online) 
		Panel a) The density of states (in arbitrary units) of UEG Cooper pairs at $r_s=6$, $T/Ry=0.11$, $ r_s\gg |k|\approx 0.05 $, 
		coupling parameter $\Gamma =1$, permittivity $\epsilon =10$, $E$ and $\omega$ are in units $T/\epsilon $. 
		Lines: 1 --- WPIMC calculation; 2 --- Femi Energy $E_F/T=0.73$.          
		Panel b) Real (line 1)  and Imagine (line 2) parts of dynamic conductivity (in arbitrary units) obtained by WPIMC; 
        3 --- plasma frequency $\omega_p=0.67$ (line 3). 
		The statistical error of the WPIMC calculations practically coincides with the amplitude of small oscillations.  
		\label{sg3}
	}
\end{figure} 

The Fig.~\ref{sg3} presents density of state (Panel a) line 1 )  and  the real (line 1)  and imagine (line 2) part of dynamic conductivity 
(Panel b) obtained by WPIMC for permittivity $\epsilon =10$ for illustrating influence of interparticle interaction 
on density of state and dynamic conductivity. Now all the characteristic features of results are the same 
as before but dependences are much more smooth.  

\begin{figure}[!h] 
	\centering
	\vskip 2mm
	\includegraphics[width=0.85\columnwidth,clip=true]{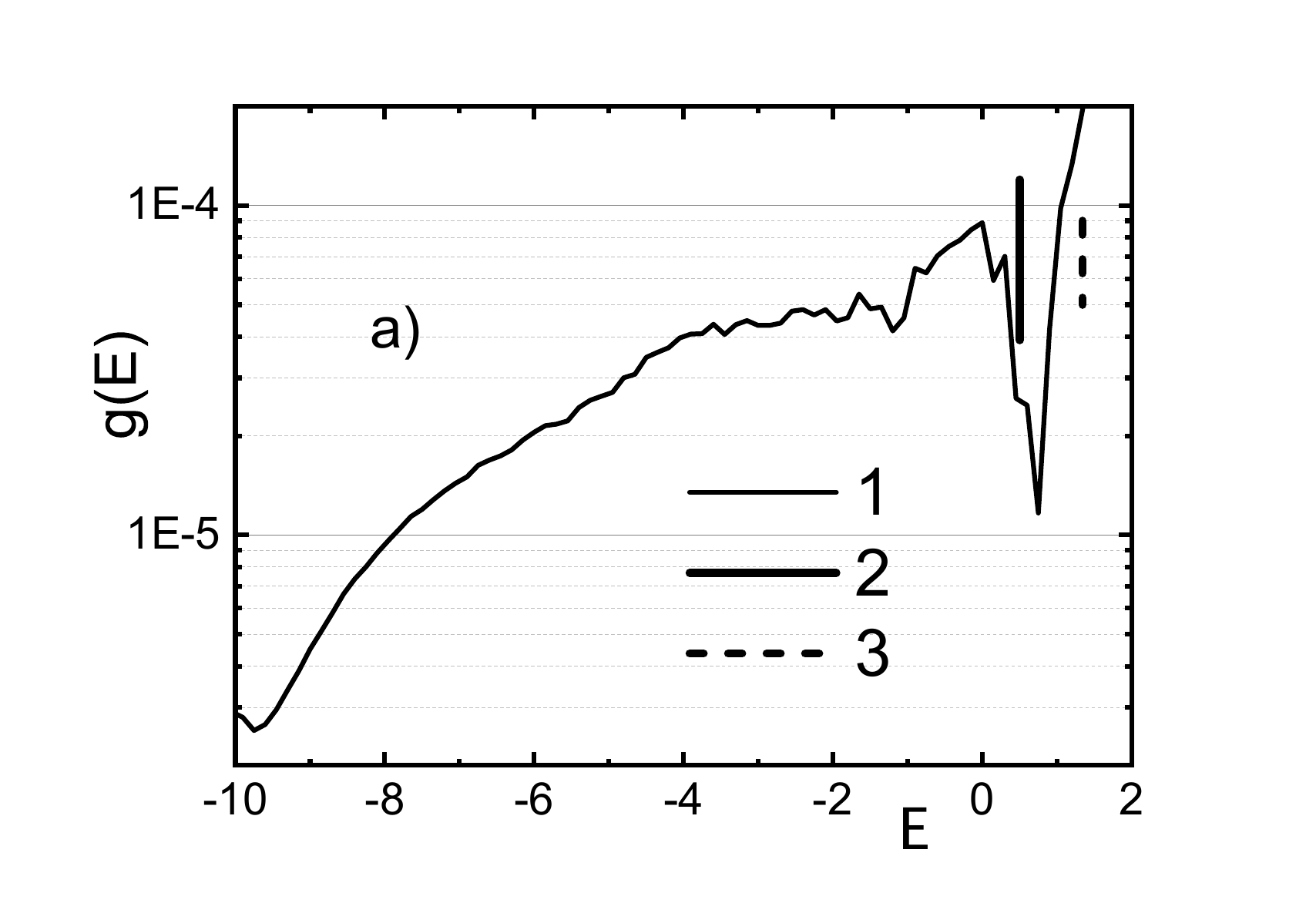}
	\includegraphics[width=0.85\columnwidth,clip=true]{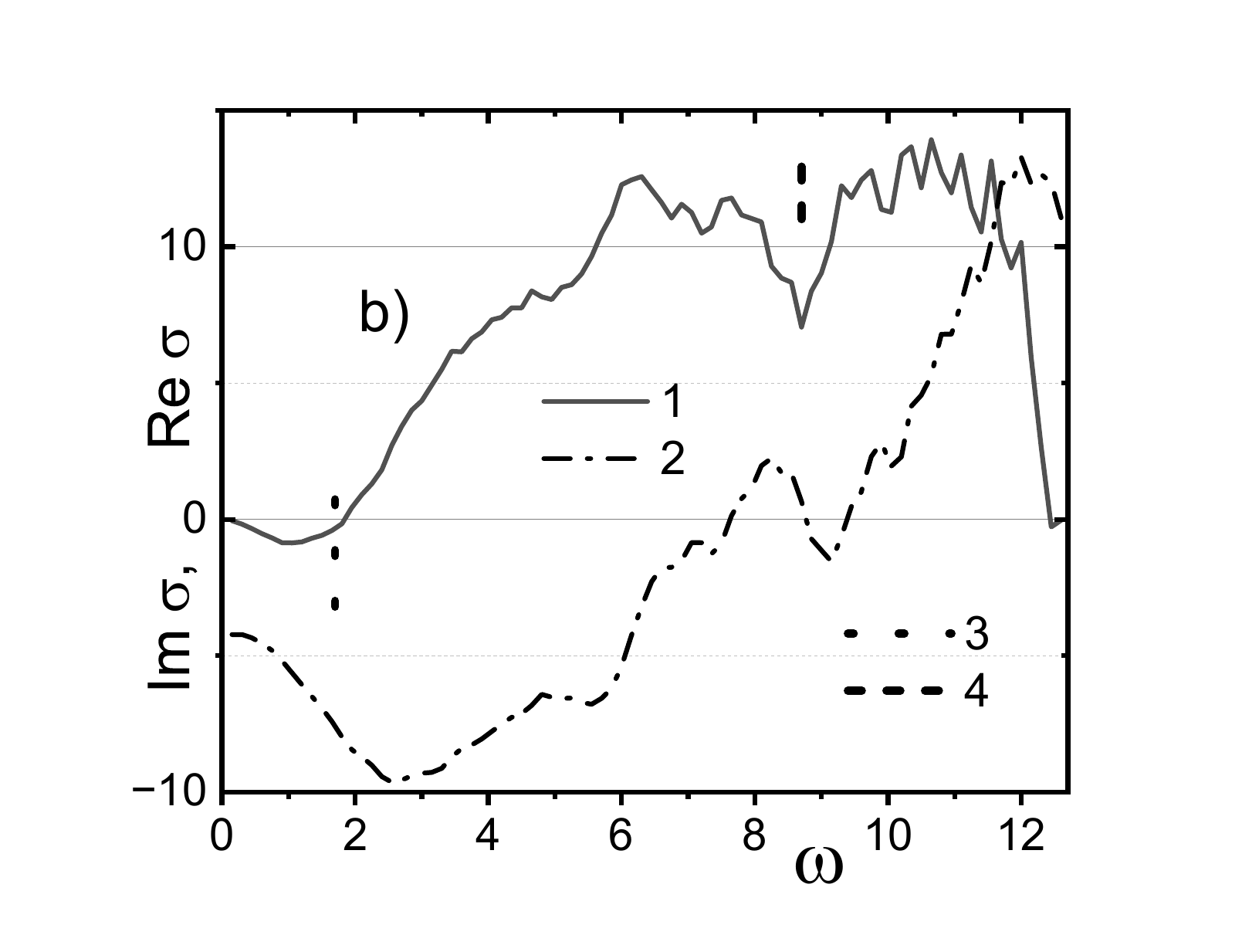}		     	
	\caption{(Color online) 
		Panel a) The density of states (in arbitrary units) of UEG Cooper pairs at $r_s=8$, $T/Ry=0.09$, $ r_s\gg |k|\approx 0.05 $, coupling parameter $\Gamma =2.8$, 
		permittivity $\epsilon =1$, $E$ and $\omega$ are in units $T$. 
		Lines: 1 --- WPIMC calculation; 2 --- Fermi Energy $E_F/T=0.5$; 3 --- statistical error (line 3).    
		Panel b). Real (line 1)  and Imagine (line 2) parts of dynamic conductivity (in arbitrary units) obtained by WPIMC. 
        Lines: 3 --- plasma frequency $\omega_p=1.7 $ ; 4 --- statistical error.  
		\label{sg2}
	}
\end{figure}

\begin{figure}[!h] 
	\centering
	\vskip 2mm
	\includegraphics[width=0.85\columnwidth,clip=true]{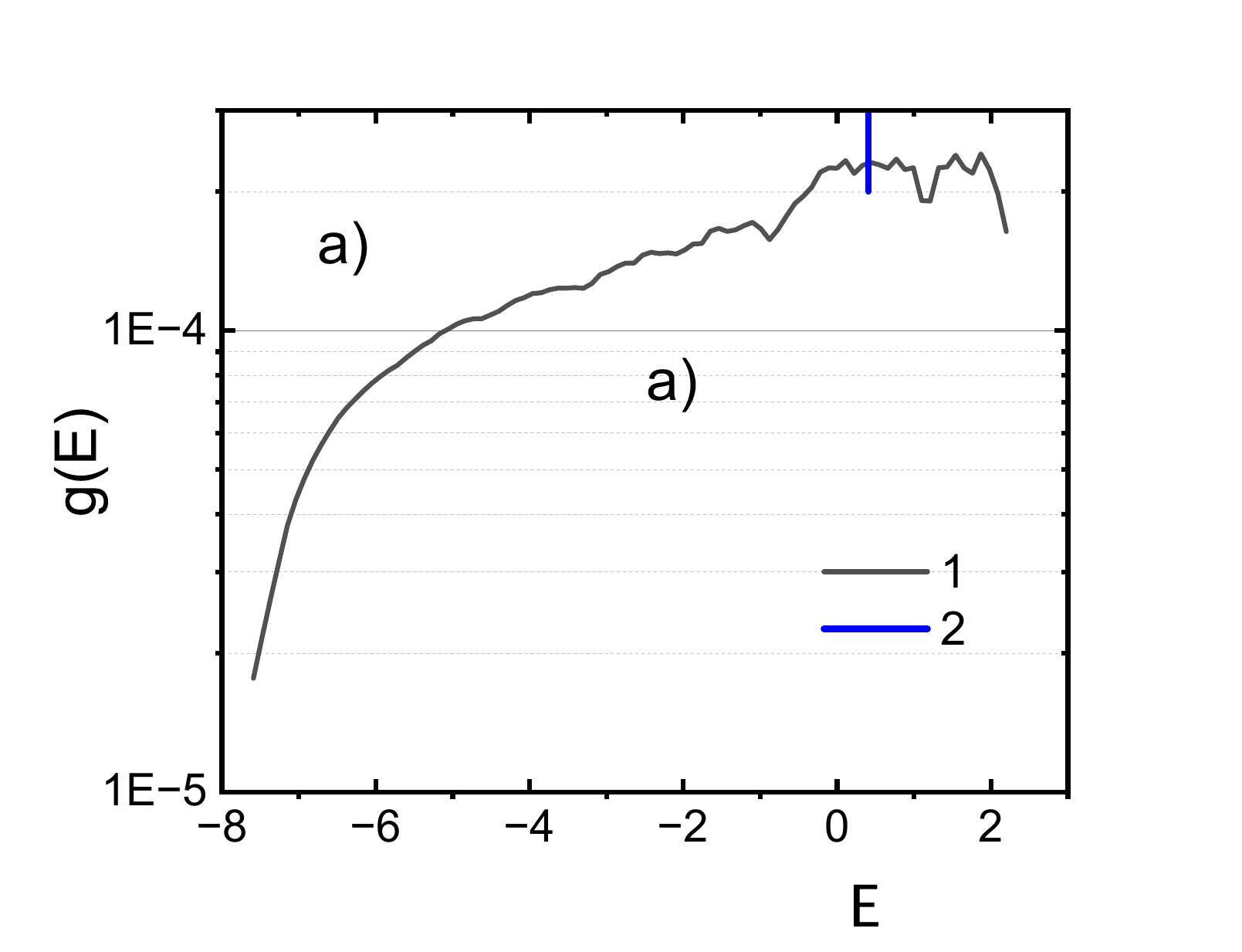}	
	\includegraphics[width=0.85\columnwidth,clip=true]{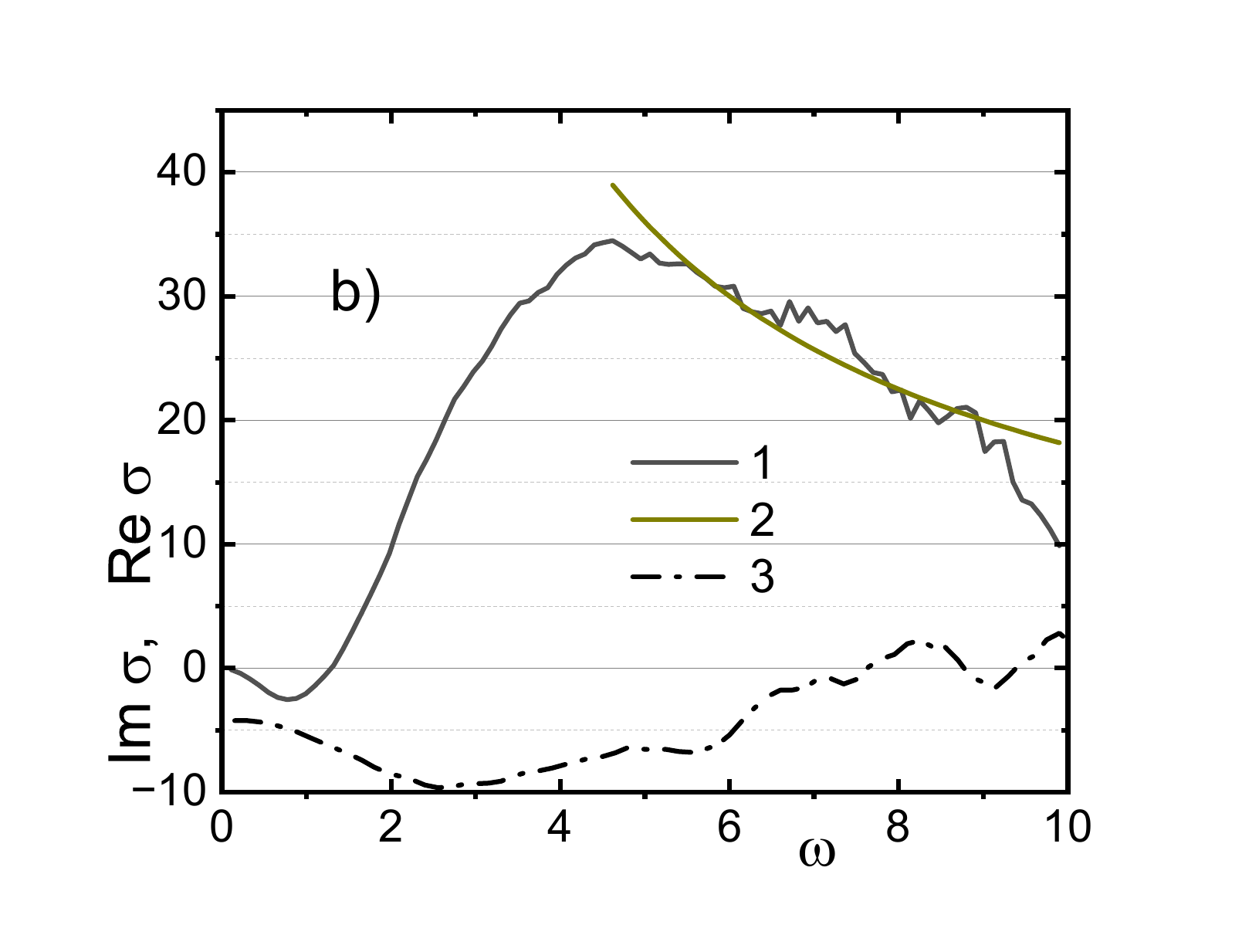}			     	
	\caption{(Color online) 
Panel a) The density of states (in arbitrary units) of UEG Cooper pairs at $r_s=8$, $T/Ry=0.11$, $ r_s\gg |k|\approx 0.05 $, coupling parameter 
$\Gamma =0.23$, permittivity $\epsilon =100$, $E$ and $\omega$ are in units $T/\epsilon $. 
Lines: 1 --- WPIMC calculation; 2 --- Fermi Energy $E_F/T=0.4$. 
Panel b). Real (line 1) and Imagine (line 3) parts of dynamic conductivity (in arbitrary units) obtained by WPIMC; 
inverse frequency dependence (line 2, $\propto  \omega^{-1}$);  plasma frequency $\omega_p=0.14 $.  
The statistical error of the WPIMC calculations practically coincides with the amplitude of small oscillations.  
		\label{sg6}
	}
\end{figure}

The Figs.~\ref{sg2} and \ref{sg6}  present the WPIMC results at lower density ($r_s=8$ ). 
At decreasing  density the pseudogap  becomes smaller and narrower as is shown by the panel a) of Fig.~\ref{sg2}. 
Oscillations of real and imagine parts of dynamic conductivity resemble ones for higher density but with certain difference (The Figs.~\ref{sg1}). 

The Fig.~\ref{sg6} presents density of state by (line 1 ) of panel a)   and  the real (line 1)  and imagine  part (line 3) 
of dynamic conductivityof panel b) obtained by WPIMC for permittivity $\epsilon =100$ for illustrating strong influence of interparticle 
interaction on density of state and dynamic conductivity. 
Now all the characteristic features of results have been strongly changed. 
The ``pseudogap'' have been disappeared replacing  by elevation and  the inverse frequency dependence (line 2) is fitting 
the real part of dynamic conductivity much better \cite{hamann2020dynamic,sturm1993dynamic}.  Negative imaginary part of dynamic conductivity  has ``inductive'' character practically 
at all considered frequencies but changing to oscillation around zero at high frequency.  

\section{Discussion}\label{sec11} 
In this work, we present the path integral \textit{real--time} quantum dynamics approach 
applied to the calculations of density of state and real and imagine parts of dynamic conductivity of strongly 
coupled UEG Cooper pairs model  describing the exchange-correlation effects in a quantum many-particle system 
at finite temperatures. 

Our article is based on combination of famous analytical theories such as the linear-response theory, 
the fluctuation-dissipation theorem, the Kramers--Kronig relations, Wigner formulation of quantum mechanics, 
the Wiener--Khinchin theorem and Monte Carlo path integral technique is  still at an early stage of maturity.   
Nevertheless even at this stage our article and  the previously published our articles 
\cite{filinov2025spectral,filinov2025density,filinov2025wigner}  
used the same approach demonstrate the numerical efficiency, robustness and general applicability. 

The developed  approach is numerically efficient such as the traditional Monte Carlo simulations for 
classical strongly coupled system of particles, what has been demonstrated in our published artucles
\cite{filinov2025spectral,filinov2025density,filinov2025wigner}. 
Here we noted that the typical approximate characteristic time of calculation for one point 
on available for us one processor core was about twenty or thirty hours, which was enough for convergence of calculated values averaging 
over several millions equilibrium configurations of 300, 600 and 900 particles represented by by twenty and forty ``beads''. 

The developed WPIMC approach will open up prospects for future research, 
allowing to calculate the response of a system to an external 
perturbation such as, for example, scattering of neutrons, electrons and photons. 
The method can be useful for many aspects of strongly coupled plasma and extreme states of matter. 


\section{Acknowledgements}
We thank Prof. M.\,Bonitz and PhD A.\,S.\, Larkin for valuable discussions.  
We thank PhD A.\,S.\, Larkin  for calculation of imaginary part for dynamic conductivity according to the 
the Kramers--Kronig relations. 

The authors acknowledge the JIHT RAS Supercomputer Centre and the Shared Resource Centre ``Far Eastern Computing Resource'' IACP FEB RAS
for providing computing time. 

I have no conflict of interest. 

I confirm I have included all available data in my main manuscript file.


\end{document}